\documentclass[
    aps,
    pra,
    twocolumn,
    nofootinbib,
    superscriptaddress,
    preprintnumbers,
    floatfix,
    10pt,
]{revtex4-2}

\usepackage[english]{babel}
\usepackage[utf8]{inputenc}
\usepackage[T1]{fontenc}
\usepackage{lmodern}

\usepackage{amssymb,amsthm,amsmath,amsfonts}
\usepackage{graphicx}
\usepackage{bm} 
\usepackage{bbm}
\usepackage{dcolumn} 
\usepackage{xcolor}

\usepackage[colorlinks=true, linkcolor=blue, citecolor=green!60!black]{hyperref}

\usepackage{booktabs}
\usepackage{siunitx}

\usepackage[nameinlink, capitalize]{cleveref}
\crefname{section}{Sec.}{Secs.}
\Crefname{section}{Section}{Sections}
\crefname{appendix}{Appendix}{Appendices}
\Crefname{appendix}{Appendix}{Appendices}

\newcommand{\IR}{\mathbb{R}}

\newcommand{\IZ}{\mathbb{Z}}

\newcommand{\CH}{\mathcal{H}}

\newcommand{\CM}{\mathcal{M}}

\newcommand{\CP}{\mathcal{P}}

\newcommand{\rmA}{\mathrm{A}}

\newcommand{\rmB}{\mathrm{B}}

\newcommand{\rmD}{\mathrm{D}}
\newcommand{\rme}{\mathrm{e}}

\newcommand{\rmi}{\mathrm{i}}

\newcommand{\rmN}{\mathrm{N}}

\renewcommand{\rmp}{\mathrm{p}} 

\newcommand{\rms}{\mathrm{s}}

\graphicspath{ {./figs/} }

\newcommand{\tp}{\mathsf{T}} 
\newcommand{\id}{\mathbbm{1}} 

\newcommand{\dd}[1]{\mathrm{d}#1\,}
\newcommand{\ddd}[1]{\mathrm{d}^2#1\,}
\DeclareMathOperator{\sinc}{sinc}
\DeclareMathOperator{\sineInt}{si} 
\renewcommand{\Re}{\operatorname{Re}}

\renewcommand{\tilde}[1]{\widetilde{#1}} 

\newcommand{\ORC}{\Delta_{\text{ORC}}}
\newcommand{\DGORC}{\Delta_{\text{DG,ORC}}}
\newcommand{\LRC}{\Delta_{\text{LRC}}}
\newcommand{\DGLRC}{\Delta_{\text{DG,LRC}}}

\newcommand{\linewidthfull}{16.3cm}
\newcommand{\linewidthhalf}{8.6cm}

\begin{document}

\title{Spatial EPR steering in spontaneous parametric down-conversion beyond the double-Gaussian approximation}

\author{Emil K.~F.~Donkersloot}
\email{emil.donkersloot@uni-jena.de}
\affiliation{Institute of Condensed Matter Theory and Optics, Friedrich-Schiller-University Jena, Max-Wien-Platz 1, 07743 Jena, Germany}

\author{Ren\'{e} Sondenheimer}%
\email{rene.sondenheimer@uni-jena.de}
\affiliation{Institute of Condensed Matter Theory and Optics, Friedrich-Schiller-University Jena, Max-Wien-Platz 1, 07743 Jena, Germany}
\affiliation{Fraunhofer Institute for Applied Optics and Precision Engineering IOF, Albert-Einstein-Str.~7, 07745 Jena, Germany}

\begin{abstract}
Einstein-Podolsky-Rosen steering criteria are important experimental and theoretical tools for certifying spatial entanglement in photon-pairs generated by spontaneous parametric down-conversion. In this work, we investigate how the widely employed double-Gaussian approximation affects this certification. For the $\sinc$-based biphoton state, algebraically decaying phase-matching tails lead to divergent second moments, preventing steering certification by the conventional linear Reid criterion based on the variances of the transverse sum and difference coordinates. Violations of this criterion predicted by the Gaussian approximation are thus artifacts of the approximation. Even optimizing the linear estimation coefficients does not restore steering certification. 
By contrast, the optimal Reid criterion and an entropic criterion can certify steering of the $\sinc$-based state, but both fail in an intermediate parameter regime in which the state remains entangled.
Exploiting the spatial reflection symmetry of the biphoton state, we construct an experimentally accessible parity-assisted steering criterion that combines spatial parity with sign-binned position or momentum measurements. This criterion certifies steering or all parameter values within the considered paraxial model.
\end{abstract}

\maketitle

\section{Introduction}
    In their seminal work of 1935, Einstein, Podolsky, and Rosen (EPR) questioned whether quantum mechanics provides a complete description of physical reality \cite{einsteinCanQuantumMechanicalDescription1935a}.
    Their argument considered two particles with perfectly correlated positions and anticorrelated momenta.
    Measuring either the position or the momentum of one particle allows the corresponding observable of the distant particle to be predicted with certainty.
    Assuming that a measurement on one particle cannot change the physical reality of the other, EPR argued that both observables must correspond to elements of reality, even though quantum mechanics does not assign sharp values to both simultaneously.
    The argument thus raised a question about the compatibility of locality and the completeness of the quantum-mechanical description, rather than demonstrating an experimental violation of the uncertainty principle \cite{reidColloquiumEinsteinPodolskyRosenParadox2009}.

    In the modern operational formulation, such correlations are characterized in terms of Einstein-Podolsky-Rosen steering.
    A bipartite state is steerable from one party to the other if the conditional states prepared by local measurements cannot be explained by a local-hidden-state model.
    Steering is distinct from entanglement and Bell nonlocality: the set of steerable states is a strict subset of the entangled states and contains the Bell-nonlocal states.
    For pure bipartite states, however, entanglement already implies steerability \cite{wisemanSteeringEntanglementNonlocality2007,cavalcantiExperimentalCriteriaSteering2009}.

    To certify EPR steering, Reid introduced a criterion based on the inferred variances of complementary observables \cite{reidDemonstrationEinsteinPodolskyRosenParadox1989, reidColloquiumEinsteinPodolskyRosenParadox2009}.
    Variance-based criteria are, however, only sufficient tests for steering and may therefore fail to certify steering even for steerable states.
    Walborn et al. introduced and experimentally tested an entropic steering criterion that can reveal EPR steering even when the variance-based Reid inequality is not violated \cite{walbornRevealingHiddenEinsteinPodolskyRosen2011}.

    In quantum optics, photon pairs generated by spontaneous parametric down-conversion (SPDC) provide an experimentally accessible platform for studying such correlations.
    In this nonlinear optical process, a pump photon is converted into two photons of lower frequency, conventionally denoted as signal and idler.
    Their transverse spatial degrees of freedom can exhibit high-dimensional entanglement, arising from the interplay between the pump-beam profile and phase matching in the nonlinear crystal \cite{walbornSpatialCorrelationsParametric2010a, lawAnalysisInterpretationHigh2004, BaghdasaryanGeneralizedDescriptionSpatioTemporalBiphotonState2022, Sevilla-GutierrezSpectralPropertiesTransverseLaguerreGaussModes2022}.
    In particular, correlations between transverse positions and momenta have enabled experimental demonstrations of the EPR paradox using photon pairs from SPDC \cite{howellRealizationEPRParadox2004}.
    This raises the question of how reliably these criteria can certify steering from experimentally accessible position- and momentum-space probability distributions.

    In the paraxial description of degenerate SPDC with a Gaussian pump beam, the transverse biphoton amplitude consists of a Gaussian function in the sum of the signal and idler transverse momenta and a sinc-shaped phase-matching function in their difference \cite{walbornSpatialCorrelationsParametric2010a,schneelochIntroductionTransverseSpatial2016}.
    For analytical convenience, the sinc function is frequently replaced by a Gaussian, leading to the double-Gaussian (DG) approximation.
    The resulting description considerably simplifies the analysis of spatial correlations and Schmidt-mode entanglement \cite{lawAnalysisInterpretationHigh2004,miattoSpatialSchmidtModes2012,schneelochIntroductionTransverseSpatial2016}.
    However, this replacement eliminates characteristic features of the $\sinc$ phase-matching function, e.g., its oscillatory side lobes and algebraically decaying momentum-space tails.
    Such differences can be particularly important for steering witnesses that depend on moments or other nonlinear functionals of the probability distribution.
    
    Previous studies have investigated the intrinsic non-Gaussianity of spatial SPDC states and EPR correlations beyond the Gaussian approximation \cite{gomezQuantifyingNonGaussianityState2012,gomezNonGaussianstateGenerationCertified2015,mouraEinsteinPodolskyRosenCorrelationsSpontaneous2024}.
    Motivated by these studies, we systematically investigate how the non-Gaussian phase-matching function affects the certification of EPR steering in the transverse spatial degrees of freedom of photon pairs generated by SPDC.
    Specifically, we consider the linear and optimal Reid criteria \cite{reidDemonstrationEinsteinPodolskyRosenParadox1989,reidColloquiumEinsteinPodolskyRosenParadox2009} and the entropic steering criterion \cite{walbornRevealingHiddenEinsteinPodolskyRosen2011}.
    We evaluate these criteria for the biphoton wave function with the $\sinc$ phase-matching function, retaining both transverse dimensions of each photon, and compare the results with the commonly used DG approximation.

    We first show analytically that the algebraically decaying tails of the sinc phase-matching function lead to logarithmically divergent momentum variances in the conventional linear Reid criterion.
    Therefore, this criterion cannot certify steering for any parameter values within the considered paraxial model.
    By contrast, the corresponding variances remain finite in the DG approximation, which predicts a violation of the steering inequality for certain parameter ranges.
    We further show that optimizing the linear inference parameters does not restore a violation of the criterion for the $\sinc$-based state.
    Thus, although the pure $\sinc$-based state is itself steerable, the linear Reid criterion is unsuitable for certifying its steering within the considered model, and the violation of the linear Reid inequality predicted by the DG model is an artifact of the Gaussian approximation.

    To overcome the limitations of the linear criterion, we investigate the optimal Reid criterion, which minimizes the average inference variances, and the entropic criterion, which has been shown to detect steering in situations where variance-based criteria fail \cite{walbornRevealingHiddenEinsteinPodolskyRosen2011}.
    Starting from the full four-dimensional transverse probability distributions, we derive expressions for the required marginal quantities that allow us to evaluate both criteria numerically.
    We find that the optimal Reid criterion certifies steering over broad parameter ranges, while the entropic criterion extends the region in which steering can be detected.
    Nevertheless, both criteria fail to certify steering for an intermediate range of the relative widths of the Gaussian pump factor the phase-matching function, even though the underlying pure biphoton state remains entangled.
    This behavior is not reproduced by the DG approximation, for which both criteria detect steering whenever the approximated state is entangled.
    Motivated by the limitation of these steering criteria for the $\sinc$-based biphoton wave function, we propose a parity-assisted steering criterion based on correlations of bounded observables.
    We demonstrate that this criterion is able to certify steering for all parameter ranges of the considered biphoton state.
    In particular, it also certifies steering in the intermediate parameter range where the Reid- and entropic criteria fail.

    The paper is structured as follows.
    In \cref{sec:fundamentals}, we introduce the transverse biphoton wave function and the variance-based and entropic steering criteria.
    In \cref{sec:methods}, we develop the methods required to evaluate these criteria for the sinc-based biphoton state.
    \Cref{sec:results} presents a comparison with the DG approximation and investigates the dependence of the criteria on the model parameters as well as their relation to the Schmidt number.
    We derive the parity-assisted steering criterion in \cref{sec:parity-steering} and apply it to the full sinc-based biphoton state.
    Finally, we summarize our findings and discuss their implications in \cref{sec:conclusions}.

\section{Fundamentals}\label{sec:fundamentals}

    \subsection{The biphoton wave function}
        The SPDC process is a non-linear optical process where a pump photon is converted to two photons, called the signal and idler photons.
        We denote the frequencies and wave vectors of the pump, signal, and idler photons by $(\omega_\rmp, \vec{k}_\rmp),\, (\omega_\rms, \vec{k}_\rms)$, and $(\omega_\rmi, \vec{k}_\rmi)$, respectively.
        Energy conservation requires $\omega_\rmp = \omega_\rms + \omega_\rmi$, while momentum conservation gives rise to the phase-matching condition.
        We work in the paraxial regime and focus on the frequency-degenerate case $\omega_\rms=\omega_\rmi$.
        We further assume collinear phase matching with equal signal and idler wave numbers and neglect spatial walk-off and angular anisotropies.
        In the following, we denote transverse wave vectors and positions by $\vec{k}_\perp$ and $\vec{r}$, respectively.
        We set $\hbar=1$, hence the transverse wave vectors $\vec{k}_\perp$ coincide with the transverse momenta $\vec{p}=\vec{k}_\perp$.
        As the momenta are more commonly referred to in the steering context, we will henceforth only refer to the transverse momenta $\vec{p}$.

        The biphoton wave function of the SPDC process in momentum space is of the following form
        \begin{equation}
            |\psi\rangle = \int \ddd{\vec{p}_\rms} \ddd{\vec{p}_\rmi} \tilde{C}(\vec{p}_\rms, \vec{p}_\rmi) |\vec{p}_\rms, \vec{p}_\rmi\rangle.
        \end{equation}
        The probability amplitude is given by
        \begin{equation}\label{eq:JPA-full-wf-mom}
            \tilde{C}(\vec{p}_\rms, \vec{p}_\rmi) = \frac{2}{\pi^{\frac{3}{2}}}b w_\rmp \exp\!\left(-\frac{w_\rmp^2 p_+^2}{4}\right) \sinc(b^2 p_-^2),
        \end{equation}
        where we introduced the sum and difference coordinates $\vec{p}_{\pm} = \vec{p}_\rms \pm \vec{p}_\rmi$ and their norms $p_\pm = \lvert \vec{p}_\pm \rvert$.
        The Gaussian factor originates from the transverse momentum distribution of the pump beam, which is assumed to have a Gaussian spatial profile with pump waist $w_\rmp$.
        The $\sinc$ factor arises from longitudinal phase matching over the finite crystal length.
        Under the considered assumptions, the longitudinal phase mismatch is given by $\Delta k_z\simeq p_-^2/(4k_\rms)$, resulting in the argument $b^2p_-^2=L\Delta k_z/2$ of the $\sinc$ function in \cref{eq:JPA-full-wf-mom} \cite{walbornSpatialCorrelationsParametric2010a,schneelochIntroductionTransverseSpatial2016}.
        The coefficient $b$ is related to the physical parameters by
        \begin{align}\label{eq:relation-to-phys-params}
            b &= \frac{1}{4} \sqrt{\frac{L\lambda}{\pi n_\rms}},
        \end{align}
        where $L$ is the crystal length, ${\lambda = \frac{2\pi c}{\omega_\rms} = \frac{2\pi c}{\omega_\rmi}}$ the vacuum wavelength of the down-converted photons, and $n_\rms$ is the corresponding refractive index of the nonlinear crystal.
        The expression for $b$ assumes equal wave numbers for signal and idler inside the crystal, as in frequency-degenerate type-I SPDC.
        For birefringent crystals, $n_\rms$ has to be evaluated for the polarization and propagation direction of the down-converted photons.
        Furthermore, we define the biphoton amplitude at an effective reference plane located at the center of the nonlinear crystal and assume that the pump waist is located at this plane throughout this work.
        With this choice, the longitudinal phase-matching integral is proportional to $\int_{-L/2}^{L/2}\mathrm{d}z\,\exp(\rmi\Delta k_z z)=L\sinc(\Delta k_zL/2)$, such that no additional phase factor appears in \cref{eq:JPA-full-wf-mom}.
        Propagation to another observation plane introduces local phase factors for the signal and idler photons, which leave the momentum-space probability distribution and the underlying entanglement unchanged, but generally modify the position-space correlations \cite{svozilikGenerationPairedPhotons2011}.

        Performing the four-dimensional Fourier transform $C(\vec r_\rms, \vec r_\rmi) \equiv (2\pi)^{-2} \int \ddd{\vec{p}_\rms} \ddd{\vec{p}_\rmi} \tilde{C}(\vec{p}_\rms, \vec{p}_\rmi) \rme^{\rmi( \vec p_\rms \vec r_\rms + \vec p_\rmi \vec r_\rmi)}$ yields the probability amplitude in position space at the same reference plane,
        \begin{equation}\label{eq:JPA-full-wf-pos}
            C(\vec r_\rms, \vec r_\rmi) = \frac{1}{2\pi^{\frac{3}{2}}}\frac{1}{b w_\rmp} \exp\!\left(-\frac{r_+^2}{4 w_\rmp^2}\right) \sineInt\!\left(\frac{r_-^2}{16b^2}\right),
        \end{equation}
        with the complementary sine integral $\sineInt(x) = \int_x^\infty \dd{t} \frac{\sin t}{t}$.\footnote{
            The sine integral $\sineInt$ is usually defined with a global minus sign \cite{weissteinSineIntegral2026}.
            For our purposes, it is convenient to use conventions with the sign choice given above.} 
        Analogously to the transverse momentum vectors, we defined $\vec r_\pm=\vec r_\rms\pm\vec r_\rmi$ and $r_\pm=|\vec r_\pm|$.
        The joint probability distributions (JPDs) are then given by
        \begin{equation}\label{eq:JPD-full-wf}
            \begin{aligned}
                \tilde{\CP}(\vec{p}_\rms,\vec{p}_\rmi) &= |\tilde{C}(\vec{p}_\rms,\vec{p}_\rmi)|^2,
                \\
                \CP(\vec{r}_\rms,\vec{r}_\rmi) &= |C(\vec{r}_\rms,\vec{r}_\rmi)|^2.
            \end{aligned}
        \end{equation}
        While the pump waist $w_\rmp$ determines the characteristic widths of the Gaussian factors in the momentum- and position-space JPDs, the phase-matching parameter $b$ controls the characteristic widths of the corresponding $\sinc^2$ and $\sineInt^2$ factors.
        The ratio of these widths, $b/w_{\rmp}$, thus controls the relative strength of the transverse correlations in both representations within the considered model.
        Since a common rescaling of the transverse coordinates leaves the entanglement unchanged, it depends only on this dimensionless parameter $b/w_{\rmp}$ \cite{lawAnalysisInterpretationHigh2004,miattoSpatialSchmidtModes2012}.
        In the remainder of the paper, we therefore express our results in terms of $b/w_{\rmp}$.

        Due to the difficulty of working with the $\sinc$ and $\sineInt$ functions, the phase-matching function is often approximated by a Gaussian \cite{schneelochIntroductionTransverseSpatial2016}.
        This leads to the so-called double-Gaussian (DG) approximation, in which the biphoton amplitude is Gaussian in both the sum and the difference momentum variable.
        This approximation amounts to $\sinc(b^2 x^2) \approx \rme^{-\alpha b^2 x^2}$, where the parameter $\alpha$ determines how closely the Gaussian reproduces relevant features of the $\sinc$ function.
        Different choices of $\alpha$ are possible, depending on the quantities of interest.
        We discuss these choices in \cref{sec:results-alpha}.
        After normalization, the JPDs in the DG approximation are thus given by
        \begin{align}
            \tilde{\CP}_{\text{DG}}(\vec{p}_\rms, \vec{p}_\rmi) &= \frac{1}{\pi^2 \sigma_+^2 \sigma_-^2}\exp\!\left(  - \frac{p_+^2}{2\sigma_+^2} - \frac{p_-^2}{2\sigma_-^2}  \right),  \label{eq:DG-approx-mom}
            \\
            \CP_{\text{DG}}(\vec{r}_\rms, \vec{r}_\rmi) &= \frac{\sigma_+^2 \sigma_-^2}{\pi^2} \exp\!\left(  - \frac{\sigma_+^2}{2} r_+^2 - \frac{\sigma_-^2}{2} r_-^2  \right), \label{eq:DG-approx-pos}
        \end{align}
        where we defined $\sigma_+ \equiv 1/w_{\rmp}$ and $\sigma_- \equiv 1/(2b\sqrt{\alpha})$ to emphasize the Gaussian structure.

    \subsection{EPR Steering} \label{sec:steering}

        Reference \cite{wisemanSteeringEntanglementNonlocality2007} defines steering as a task between two parties, Alice and Bob.
        Alice prepares a bipartite quantum state and sends one part to Bob.
        Alice's task is to convince Bob that the state they share is entangled, by measuring their respective subsystems and communicating their results classically.
        Bob trusts his own measurements but does not trust Alice and will only accept her claim if no local hidden state (LHS) model is able to explain their measurement results.
        If this can be achieved for some quantum state $\hat\rho$, the state is said to be \emph{steerable} from Alice to Bob.
        EPR steering and the demonstration of the EPR paradox describe the same form of nonlocality \cite{cavalcantiExperimentalCriteriaSteering2009}.
        Reference \cite{wisemanSteeringEntanglementNonlocality2007} showed that steerability is a stricter condition than entanglement.
        That is, there exist states which are entangled but not steerable.
        For pure states, however, both conditions coincide.
        We will be concerned with experimentally accessible criteria that test for steerability of the biphoton state produced in SPDC.

        In Ref.\ \cite{cavalcantiExperimentalCriteriaSteering2009}, two main types of steering criteria were identified: the \emph{multiplicative variance} and the \emph{additive convex} criteria.
        The most prominent example of the former is the \emph{Reid criterion} \cite{reidDemonstrationEinsteinPodolskyRosenParadox1989,reidColloquiumEinsteinPodolskyRosenParadox2009}.
        The Reid criterion is close in spirit to the original EPR paradox \cite{einsteinCanQuantumMechanicalDescription1935a}, as it is based on a violation of the uncertainty bound on inferred variances imposed by an LHS model.
        Another criterion, based on conditional entropies, was proposed in Ref.\ \cite{walbornRevealingHiddenEinsteinPodolskyRosen2011} and experimentally tested using spatially entangled photons generated by SPDC.
        The entropic criterion is generally stronger than the variance-based Reid criterion, while both criteria become equivalent for Gaussian JPDs.
        We compare both criteria in \cref{sec:results} for the SPDC state under study.

    \subsection{The Reid criterion}

        For the definition and properties of the Reid criterion and its variants, we closely follow the discussion in Ref.~\cite{cavalcantiExperimentalCriteriaSteering2009}.

        Consider two systems of Alice and Bob ($\rmA$ and $\rmB$) with conjugate variables $\hat{r}_{\rmA/\rmB}$ and $\hat{p}_{\rmA/\rmB}$, satisfying $[\hat{r}_{i}, \hat{p}_j] = \rmi\, \delta_{ij}$ (where $i,j = \rmA,\rmB$).
        Here, $r$ and $p$ denote one Cartesian component of the transverse position and momentum, respectively, chosen along the same axis.
        Let $r_\rmB^\text{est}(r_\rmA)$ denote an estimate of Bob's measurement outcome $r_\rmB$ based on Alice's outcome $r_\rmA$.
        The mean squared error of this inferred quantity is the \emph{average inference variance} given by
        \begin{align}
            \Delta^2_\text{inf} r_\rmB &= \left\langle  [r_\rmB - r_\rmB^\text{est}(r_\rmA)]^2 \right\rangle \notag
            \\
            &= \int \dd{r_\rmA} \dd{r_\rmB} \CP(r_\rmA, r_\rmB) [r_\rmB - r_\rmB^\text{est}(r_\rmA)]^2.
        \end{align}
        The corresponding quantity for $p_\rmB$ is defined analogously.
        Since the biphoton state considered in this work is symmetric under exchange of $\rmA$ and $\rmB$, we drop the index in the inferred variance and simply write $\Delta^2_\text{inf} r$ and $\Delta^2_\text{inf} p$.
        If the measurement results of Alice and Bob can be explained by an LHS model, the inferred variances must satisfy an uncertainty bound following from the Heisenberg uncertainty relation for Bob's local quantum states~\cite{cavalcantiExperimentalCriteriaSteering2009},
        \begin{equation}
            \Delta_\text{inf} r \, \Delta_\text{inf} p \geq \frac{1}{2}.
        \end{equation}
        If this inequality is violated, then the LHS model is unable to explain the experiment such that steering, and hence entanglement, is certified.
        Violation of this inequality will be referred to as fulfillment of the Reid criterion.

        There are various choices for $r_\rmB^\text{est}(r_\rmA)$, giving different criteria.
        The best estimate, i.e., the estimate which minimizes the inferred variances, is given by the mean of the conditional distribution $\CP(r_\rmB|r_\rmA) = \CP(r_\rmA, r_\rmB) / \CP(r_\rmA)$ \cite{reidColloquiumEinsteinPodolskyRosenParadox2009}.
        The inferred variances are then given by
        \begin{align}
            \Delta^2_{\text{inf}}r|_\text{min} &= \int \dd{r_\rmA} \CP(r_\rmA) \Delta^2(r_\rmB|r_\rmA),
            \\
            \Delta^2_{\text{inf}}p|_\text{min} &= \int \dd{p_\rmA} \tilde{\CP}(p_\rmA) \Delta^2(p_\rmB|p_\rmA),
        \end{align}
        where $\CP(r_\rmA)$ and $\tilde{\CP}(p_\rmA)$ are the marginal probability distributions for $r_\rmA$ and $p_\rmA$, and $\Delta^2(r_\rmB|r_\rmA)$ and $\Delta^2(p_\rmB|p_\rmA)$ are the conditional variances of $r_\rmB$ and $p_\rmB$ given $r_\rmA$ and $p_\rmA$, respectively.
        We introduce the $n$-th marginal moments as
        \begin{equation}
            \CM_n(r_\rmA) = \int \dd{r_\rmB} r_\rmB^n\, \CP(r_\rmA, r_\rmB)
        \end{equation}
        and similarly $\tilde{\CM}_n(p_\rmA)$.
        The inferred variances can then be expressed as
        \begin{equation}\label{eq:inferred-variances-general}
            \Delta^2_{\text{inf}}r|_\text{min} = \int \dd{r_\rmA} \left( \mathcal{M}_2(r_\rmA) - \frac{\mathcal{M}_1(r_\rmA)^2}{\mathcal{M}_0(r_\rmA)} \right)
        \end{equation}
        and similarly for $\Delta^2_{\text{inf}} p|_\text{min}$.
        We can now define the \emph{optimal Reid criterion} (ORC) as
        \begin{equation}\label{eq:ORC-general}
            \ORC \equiv 2\, \Delta_{\text{inf}} r|_\text{min} \, \Delta_{\text{inf}} p|_\text{min} < 1.
        \end{equation}
        We have normalized the criterion such that steering is certified for values below one, facilitating its comparison with the entropic criterion introduced below.

        Another popular choice for $r_\rmB^\text{est}(r_\rmA)$ is a linear estimate $r_\rmB^\text{est}(r_\rmA) = g\, r_\rmA + \langle r_\rmB - g\, r_\rmA \rangle$ with $g \in \IR$, as shown in \cite{reidColloquiumEinsteinPodolskyRosenParadox2009}.
        A similar expression for $p_\rmB^\text{est}(p_\rmA)$ yields the \emph{linear Reid criterion}  (LRC)\footnote{`Linear' because of the linear estimate.
            Not to be confused with the `linear EPR-steering criterion' introduced in \cite{cavalcantiExperimentalCriteriaSteering2009}.}
        \begin{equation}\label{eq:LRC-general}
            \LRC \equiv 2\, \Delta(r_\rmB - g\, r_\rmA) \, \Delta(p_\rmB - \tilde{g}\, p_\rmA) < 1.
        \end{equation}
        Here, $g$ and $\tilde{g}$ are real parameters that can be chosen freely, with the goal of minimizing $\LRC$ while simultaneously remaining accessible experimentally.
        Linear criteria are an attractive choice as they are usually easier to measure than the full conditional distributions required to evaluate the optimal inference variances \cite{reidColloquiumEinsteinPodolskyRosenParadox2009}.
        A particularly simple choice for the linear estimate is $g = \pm 1$ and $\tilde{g} = \mp 1$.
        This choice only requires measuring the variances of position and momentum sums or differences.
        The corresponding correlations have been investigated in numerous experiments, often characterized by Gaussian fits to the measured distributions \cite{howellRealizationEPRParadox2004, dangeloIdentifyingEntanglement2004, almeidaExperimentalInvestigationQuantum2005, edgarImagingHighDimensionalSpatial2012, moreauRealizationPurelySpatial2012, moreauEinsteinPodolskyRosenTwin2014, ndaganoImagingCertifyingHigh2020, courmeManipulationCertification2023, courmeQuantifyingHighDimensional2023, Brambila:2025mms, kunduVerificationContinuousVariable2026}.
        In the following, we refer to the smaller value obtained from these two sign combinations as the LRC, and to the minimum over arbitrary linear estimation coefficients as the minimized LRC.

    \subsection{The entropic criterion}
        The entropic criterion introduced in Ref.~\cite{walbornRevealingHiddenEinsteinPodolskyRosen2011} is based on an entropic uncertainty relation involving the conditional differential entropies $h(r_\rmB | r_\rmA)$ and $\tilde{h}(p_\rmB | p_\rmA)$.
        The conditional entropies are given by
        \begin{align}
            h(r_\rmB | r_\rmA) &= - \int \dd{r_\rmA} \dd{r_\rmB} \CP(r_\rmA, r_\rmB) \ln \CP(r_\rmB | r_\rmA) \notag
            \\
            &= - \int \dd{r_\rmA} \dd{r_\rmB} \CP(r_\rmA, r_\rmB) \ln \CP(r_\rmA , r_\rmB) \nonumber
            \\
            &\quad + \int \dd{r_\rmA} \CP(r_\rmA) \ln \CP(r_\rmA), \label{eq:conditional-entropy-general}
        \end{align}
        and similarly for $\tilde{h}(p_\rmB | p_\rmA)$.
        It can be shown that, under the assumption of an LHS model, the following inequality holds
        \begin{equation}
            h(r_\rmB | r_\rmA) + \tilde{h}(p_\rmB | p_\rmA) \geq 1 + \ln \pi.
        \end{equation}
        This leads us to define the \emph{entropic criterion} (EC)
        \begin{equation}
            \CH \equiv \frac{h(r_\rmB | r_\rmA) + \tilde{h}(p_\rmB | p_\rmA)}{1 + \ln\pi} < 1,
        \end{equation}
        certifying EPR steering.

        As previously mentioned, Ref.~\cite{walbornRevealingHiddenEinsteinPodolskyRosen2011} showed that the EC is at least as strong as the ORC and can be strictly stronger for non-Gaussian states.
        Hence, a violation of the ORC implies a violation of the EC, i.e., $\ORC < 1 \Rightarrow \CH < 1$, while the converse does not generally hold.

    \subsection{Entanglement of the biphoton wave function}\label{sec:entanglementBiphoton}

        As we will later see, the criteria introduced above cannot always certify steering of the biphoton state described by \cref{eq:JPA-full-wf-mom,eq:JPA-full-wf-pos}.
        This does not mean, however, that the state does not exhibit EPR correlations or entanglement.
        As mentioned previously, steerability and entanglement are equivalent for pure states.
        A common quantity to quantify entanglement is the Schmidt number.
        Given the Schmidt decomposition \cite{nielsenQuantumComputationQuantum2012} of a state $|\psi\rangle = \sum_n \sqrt{\lambda_n} |\phi^\rms_n\rangle |\phi^\rmi_n\rangle$, where $\lambda_n$ are the Schmidt coefficients satisfying $\sum_n\lambda_n=1$, the Schmidt number is defined as the effective number of occupied Schmidt modes $K = \left( \sum_n \lambda_n^2 \right)^{-1}$.
        For pure bipartite states, $K=1$ if and only if the state is separable.
        For the sinc-based biphoton wave function considered here, the Schmidt number satisfies $K>1$ for all finite, positive values of $b/w_\rmp$, i.e., the state is entangled for all physical parameter choices \cite{lawAnalysisInterpretationHigh2004}.
        More generally, the non-Gaussian phase-matching function prevents separability within the sum- and difference-momentum structure, consistent with analogous results for joint spectral amplitudes \cite{quesadaGaussianFunctionsAre2018}.
        By contrast, the biphoton wave function in the DG approximation becomes separable at the single value $b/w_\rmp=1/(2\sqrt{\alpha})$ of the dimensionless parameter.
        This condition can be fulfilled by an entire family of physical configurations with different pump waists, crystal lengths, and wavelengths.
        For instance, for a given crystal length and wavelength, this condition determines a specific pump waist at which the state becomes separable, $w_{\rmp} = \frac{\sqrt{\alpha}}{2} \sqrt{\frac{L \lambda}{\pi n_\rms}}$ \cite{gilaberteBassetExperimentalAnalysis2023}.

        Hence, any inability of an EPR criterion to certify steering of the sinc-based biphoton state reflects the limitations of the criterion rather than the absence of steering or entanglement.
        As we will show, none of the Reid and entropic criteria considered above certifies steering over the entire parameter range.

\section{Methods}\label{sec:methods}
    In SPDC, the transverse position and wave-vector observables are two-dimensional, $\hat{\vec{r}}_{\rms/\rmi} = (\hat{r}_{\rms/\rmi,x}, \hat{r}_{\rms/\rmi,y})$ and $\hat{\vec{p}}_{\rms/\rmi} = (\hat{p}_{\rms/\rmi,x}, \hat{p}_{\rms/\rmi,y})$.
    Since the steering criteria introduced in \cref{sec:fundamentals} are formulated for one-dimensional conjugate variables, we consider corresponding Cartesian components of the position and the wave vector.
    Due to the rotational symmetry of the biphoton state considered here, we can choose the $x$-component without loss of generality and work with the marginal probability distribution $\CP(r_{\rms,x}, r_{\rmi,x}) = \int \dd{r_{\rms,y}} \dd{r_{\rmi,y}} \CP(\vec{r}_\rms, \vec{r}_\rmi)$.
    The adapted marginal moments are then given by
    \begin{equation}\label{eq:Mn-General}
        \mathcal{M}_n(r_{\rms,x}) = \int \dd{r_{\rms,y}}\! \int \ddd{\vec{r}_\rmi} r_{\rmi,x}^n \CP(\vec{r}_\rms, \vec{r}_\rmi).
    \end{equation}
    The corresponding marginal moments in momentum space are defined analogously.

    The marginal moments, as they appear in \cref{eq:Mn-General}, are computationally demanding to evaluate.
    They involve three-dimensional integrals whose direct numerical evaluation is challenging due to the increasingly rapid oscillations and algebraically decaying tails.
    We can, however, reduce them to one-dimensional integrals.
    To this end, we introduce the auxiliary function
    \begin{multline}\label{eq:mn-helper}
        m_n(\beta, \gamma, \xi_x, t) \equiv \int_{\IR} \dd{\xi_y} \int_{\IR^2} \ddd{\vec{\zeta}}\, \zeta_x^n
        \\
        \times \exp\left[- \left(\lvert \vec{\xi} \rvert^2 + \lvert \vec{\zeta} \rvert^2\right) (\beta - \rmi t \gamma) - 2 \vec{\xi} \cdot \vec{\zeta}\, (\beta + \rmi t \gamma)\right],
    \end{multline}
    where $(\vec{\xi},\vec{\zeta})=(\vec{r}_\rms,\vec{r}_\rmi)$ in position space and $(\vec{\xi},\vec{\zeta})=(\vec{p}_\rms,\vec{p}_\rmi)$ in momentum space.
    The parameters $\beta,\gamma,t>0$ are specified below for the respective representations.
    These integrals can be evaluated analytically.
    For our purposes, we require $n=0,1,2$, yielding
    \begin{align}
        m_0(\beta,\gamma,\xi_x,t) &= \frac{\pi^{3/2}}{2\sqrt{\beta \gamma t}} \exp\!\left( - \xi_x^2 \frac{4\beta\gamma t}{\gamma t + \rmi \beta} \right) \frac{\rmi}{(\gamma t + \rmi \beta)^{1/2}},
        \\
        m_1(\beta,\gamma,\xi_x ,t) &= \frac{\pi^{3/2}}{2\sqrt{\beta \gamma t}} \exp\!\left( - \xi_x^2 \frac{4\beta\gamma t}{\gamma t + \rmi \beta} \right) \frac{\rmi \xi_x (\gamma t- \rmi \beta)}{(\gamma t+ \rmi \beta)^{3/2}},
        \\
        m_2(\beta,\gamma,\xi_x,t) &= \frac{\pi^{3/2}}{4 \sqrt{\beta \gamma t}} \exp\!\left( - \xi_x^2 \frac{4\beta\gamma t}{\gamma t + \rmi \beta} \right) \nonumber
        \\
        &\quad \times \frac{-(\gamma t + \rmi \beta) + 2\rmi \xi_x^2 (\gamma t - \rmi \beta)^2}{(\gamma t + \rmi \beta)^{5/2}}.
    \end{align}
    In position space, we can use the representation $\sineInt(x) = \int_1^\infty \dd{s} \frac{\sin(x s)}{s}$ for $x>0$ to derive the identity
    \begin{align}
        \sineInt^2(x) = \Re &\left[\int_0^\infty \dd{t} \frac{\ln(t+1)}{t} \rme^{\rmi t x} \right.
        \notag \\
            &\quad \left. - \int_2^\infty \dd{t} \frac{\ln(t-1)}{t} \rme^{\rmi t x} \right],
    \end{align}
    with $\sineInt(0) = \frac{\pi^2}{4}$ by analytic continuation.
    Inserting this into \cref{eq:Mn-General}, we arrive at
    \begin{align}\label{eq:Mn-pos}
        \CM_n(r_{\rms,x}) &= \frac{1}{4\pi^3 b^2 w_\rmp^2} \Re \left[
            \int_0^\infty \dd{t} \frac{\ln(t+1)}{t} \right.
            \nonumber
        \\
            &\quad \times m_n\!\left( \frac{1}{2 w_\rmp^2}, \frac{1}{16b^2}, r_{\rms,x}, t \right)
            \nonumber
        \\
            &\quad \left. - \int_2^\infty \dd{t} \frac{\ln(t-1)}{t} m_n\!\left( \frac{1}{2 w_\rmp^2}, \frac{1}{16b^2}, r_{\rms,x}, t \right)  \right].
    \end{align}

    In momentum space, we employ the identity $\sinc^2(x) = 2\Re \int_0^1 \dd{t} (1-t) \rme^{2 \rmi t x}$ and find
    \begin{align}\label{eq:Mn-mom}
        \tilde{\CM}_n(p_{\rms,x}) &= \frac{8b^2 w_\rmp^2}{\pi^3} \Re \int_0^1 \dd{t} (1-t)
        \nonumber
        \\
        &\quad \times m_n\!\left( \frac{w_\rmp^2}{2}, 2b^2, p_{\rms,x}, t \right).
    \end{align}
    We can now use these expressions to evaluate the various steering criteria introduced in \cref{sec:fundamentals}.

    \subsection{Optimal Reid criterion} \label{sec:methods-ORC}

        In the DG approximation, the conditional variances can be evaluated analytically, yielding
        \begin{align}
            \Delta_{\text{DG,inf}}^2\, r &= \frac{1}{\sigma_+^2 + \sigma_-^2},
            \\
            \Delta_{\text{DG,inf}}^2\, p &= \frac{\sigma_+^2 \sigma_-^2}{\sigma_+^2 + \sigma_-^2},
            \\
            \Rightarrow \DGORC &= 2\, \frac{\sigma_+ \sigma_-}{\sigma_+^2 + \sigma_-^2}.
        \end{align}

        To compute the ORC for the $\sinc$-based wave function, we need a numerically robust scheme to compute $\CM_n$ and $\tilde{\CM}_n$.
        The two integrals in $\mathcal{M}_n(r_{\rms,x})$ can be combined by substituting $t\to t+2$ in the second integral.
        We then deform the integration contour to the positive imaginary axis, setting $t= \frac{\rmi}{4\gamma\xi^2} u^2$.
        For the unshifted term, the exponential factor in $m_n$ becomes real and damped.
        The shifted term retains a complex phase, but the contour deformation can nevertheless improve numerical stability.

        In momentum space, we first map the finite interval to a half-infinite interval via $t=s/(1+s)$ and then set $s = \frac{\rmi}{4\gamma\xi^2} u^2$.
        Near $u=0$, the exponential factor behaves as $\exp(-u^2)$.
        Thus, the transformation replaces the leading oscillatory behavior near the integration endpoint by exponential damping, although a residual complex phase remains.

    \subsection{The linear Reid criterion} \label{sec:methods-LRC}
        We now consider the LRC from \cref{eq:LRC-general} and show that it cannot certify steering of the sinc-based biphoton state.
        We first consider the LRC with $g=\pm 1$ and $\tilde{g}=\mp 1$ because the corresponding sum- and difference-coordinate variances are commonly used in experimental studies of spatial EPR correlations \cite{howellRealizationEPRParadox2004,courmeQuantifyingHighDimensional2023}.
        We define
        \begin{equation}
            \Delta_{\pm} \equiv \Delta(r_{\rms,x}\pm r_{\rmi,x})\, \Delta(p_{\rms,x}\mp p_{\rmi,x}),
        \end{equation}
        such that $\LRC=2\min(\Delta_+,\Delta_-)$.

        Consider $\Delta^2(p_{\rms,x}-p_{\rmi,x}) \equiv \Delta^2(p_{-,x}) = \langle p_{-,x}^2 \rangle - \langle p_{-,x}\rangle^2$.
        We can show
        \begin{align}
            \langle p_{-,x}^n \rangle &= \int \ddd{\vec p_\rms} \ddd{\vec p_\rmi}\, p_{-,x}^n\, \tilde{\CP}(\vec p_\rms, \vec p_\rmi)
            \notag
            \\
            &= \frac{b^2 w_\rmp^2}{\pi^3} \int \ddd{\vec p_+}\, \rme^{-\frac{w_\rmp^2}{2} p_+^2}
            \int \ddd{\vec p_-}\, p_{-,x}^n\, \sinc^2(b^2p_-^2)
            \notag
            \\
            &= \begin{cases}
            0 & n=1, \\
                \infty & n=2.
            \end{cases}
        \end{align}
        The first moment vanishes by symmetry, while for $n=2$ rotational symmetry gives $\langle p_{-,x}^2\rangle = (\pi b^2)^{-1}\int_0^\infty\dd{u}\,\sin^2(u)/u$, which diverges logarithmically.
        Since $\Delta^2(r_{+,x})>0$, we conclude that $\Delta_+=\infty$.
        Similarly, the asymptotic behavior $\sineInt(u)\sim\cos(u)/u$ implies $\Delta^2(r_{-,x})=\infty$ and hence $\Delta_-=\infty$.
        Thus, the LRC for the actual $\sinc$-based wave function cannot certify steering for any finite, positive value of $b/w_\rmp$ within the considered model.

        In the Gaussian approximation, however, the corresponding variances remain finite and it is straightforward to derive
        \begin{align}
            \Delta_{\text{DG},+} &= \frac{\sigma_-}{\sigma_+}, & \Delta_{\text{DG},-} &= \frac{\sigma_+}{\sigma_-}.
        \end{align}
        Taking the smaller value of the two sign combinations, we obtain $\DGLRC=2\min(\Delta_{\text{DG},+},\Delta_{\text{DG},-})$.

        The different behavior of the LRC for the sinc-based and DG models originates from the distinct asymptotic properties of their distributions.
        The momentum-space JPD for the DG approximation decays exponentially as $p_-\to\infty$, while for the full wave function it only decays according to a power law $\tilde{\CP}(\vec p_\rms,\vec p_\rmi)\in O(p_-^{-4})$ for fixed $p_+$.
        An analogous algebraic tail occurs in the position-space JPD, leading to the divergence of the position-difference variance.

        We now extend the analysis to the minimized LRC, where the linear estimation coefficients $g$ and $\tilde{g}$ are chosen freely.
        Expressing the variances of the linear estimation errors in terms of the sum and difference coordinates, we obtain
        \begin{align}
            \Delta^2(r_{\rmi,x}-g r_{\rms,x}) &= \frac{(1-g)^2}{4} \Delta^2 r_{+,x} + \frac{(1+g)^2}{4} \Delta^2 r_{-,x},
            \\
            \Delta^2 (p_{\rmi,x}-\tilde{g}p_{\rms,x}) &= \frac{(1-\tilde g)^2}{4} \Delta^2 p_{+,x} + \frac{(1 + \tilde g)^2}{4} \Delta^2 p_{-,x}.
        \end{align}
        The cross terms involving $\langle r_{+,x} r_{-,x} \rangle$ and $\langle p_{+,x} p_{-,x} \rangle$ vanish because the sum and difference coordinates are statistically independent and have zero mean.
        As shown above, the variances of the difference coordinates diverge in both position and momentum space, whereas the corresponding sum-coordinate variances remain finite.
        Therefore, both inferred variances are finite only for $g=\tilde{g}=-1$.
        Using $\Delta^2(r_{+,x}) = w_{\rmp}^2$ and $\Delta^2(p_{+,x})=1/w_{\rmp}^2$, we obtain
        \begin{align}
            \min_{g, \tilde{g}} \LRC = 2\,\Delta(r_{+,x})\,\Delta(p_{+,x}) = 2.
        \end{align}
        Thus, even when optimizing over arbitrary linear estimation coefficients, the LRC cannot certify steering of the sinc-based biphoton state for any parameter value within the considered model.

        The divergence of the second moments also highlights the importance of transverse dimensionality when comparing our results with earlier one-dimensional treatments of spatial SPDC correlations \cite{gomezQuantifyingNonGaussianityState2012,gomezNonGaussianstateGenerationCertified2015}.
        Reference \cite{gomezQuantifyingNonGaussianityState2012} justifies the restriction to one transverse dimension by the rotational symmetry of the biphoton state.
        In Ref.~\cite{gomezNonGaussianstateGenerationCertified2015}, the corresponding justification is given for the double-Gaussian state, for which the two transverse directions factorize.
        However, rotational symmetry alone does not justify this reduction for the sinc-based state, where the relevant Cartesian distributions must be obtained by marginalizing over the orthogonal components rather than setting them to zero.
        This distinction directly affects the second moments.
        In the one-dimensional restriction, the momentum-difference distribution decays as $O(|p_{-,x}|^{-4})$, whereas the corresponding Cartesian marginal of the full two-dimensional state decays as $O(|p_{-,x}|^{-3})$.
        Consequently, the second moment converges in the former case but diverges logarithmically in the latter.

    \subsection{The entropic criterion}\label{sec:methods-EC}
        In order to compute the conditional entropies of \cref{eq:conditional-entropy-general}, we evaluate  the following integrals
        \begin{align}
            I_1 &= \int \dd{r_{\rms,x}} \dd{r_{\rmi,x}} \CP(r_{\rms,x}, r_{\rmi,x}) \ln \CP(r_{\rms,x}, r_{\rmi,x}),
            \\
            I_2 &= \int \dd{r_{\rms,x}} \CM_0(r_{\rms,x}) \ln \CM_0(r_{\rms,x}),
        \end{align}
        and $h(r_{\rmi,x} | r_{\rms,x}) = -I_1 + I_2$.
        Similarly, $\tilde{h}(p_{\rmi,x} | p_{\rms,x}) = -\tilde{I}_1 + \tilde{I}_2$.
        To evaluate $I_2$ and $\tilde{I}_2$ numerically, we use \cref{eq:Mn-pos,eq:Mn-mom} and perform the same integral contour deformations as in \cref{sec:methods-ORC}.
        By contrast, $I_1$ and $\tilde{I}_1$ can be simplified analytically.
        Exploiting the factorization of the JPDs in sum and difference coordinates and the integral representations introduced in the beginning of \cref{sec:methods}, we arrive at
        \begin{align}
            I_1 &= \ln\!\left(  \frac{1}{\sqrt{2}\pi^2} \frac{1}{b w_\rmp}  \right) + \frac{2c}{\pi^{3/2}} - \frac{1}{2},
            \\
            \tilde{I}_1 &= \ln\!\left( \frac{2}{\pi^2} b w_\rmp \right) + \frac{\tilde{c}}{\pi^{3/2}} - \frac{1}{2},
        \end{align}
        where $c$ and $\tilde{c}$ are dimensionless constants.
        They are given by $c = 2 \int_0^\infty \dd{x}\, F(x^2) \ln F(x^2)$ and $\tilde{c} = 2 \int_0^\infty \dd{x}\, \tilde{F}(x^2) \ln\tilde{F}(x^2)$, with
        \begin{align}
            F(x) &= \int_0^{\infty} \dd{t}\, \frac{\ln(t+1)}{t^{3/2}} \cos\left( t x+\frac{\pi}{4} \right) \notag
            \\
            &\quad - \int_2^\infty \dd{t}\, \frac{\ln(t-1)}{t^{3/2}} \cos\left( t x+\frac{\pi}{4} \right), \label{eq:EC-F-Pos}
            \\
            \tilde{F}(x) &= 2 \int_0^1 \dd{t}\, \frac{1-t}{\sqrt{t}} \cos\left( t x+\frac{\pi}{4} \right).\label{eq:EC-F-Mom}
        \end{align}
        As $c$ and $\tilde{c}$ do not depend on the parameters of the SPDC process, they only need to be evaluated once.
        Numerically, we obtain $c \approx -0.1300749$ and $\tilde{c} \approx 0.5437761$.
        Their numerical computation is detailed in \cref{app:constantsEC}.

        For the DG approximation, the conditional distributions are Gaussian, such that the entropic criterion reduces to
        \begin{equation}
            \ln\DGORC<0 \iff \DGORC<1.
        \end{equation}
        Thus, it is equivalent to the ORC.

\section{Results} \label{sec:results}

    \begin{figure*}[t]
        \centering
        \includegraphics[width=\linewidthfull]{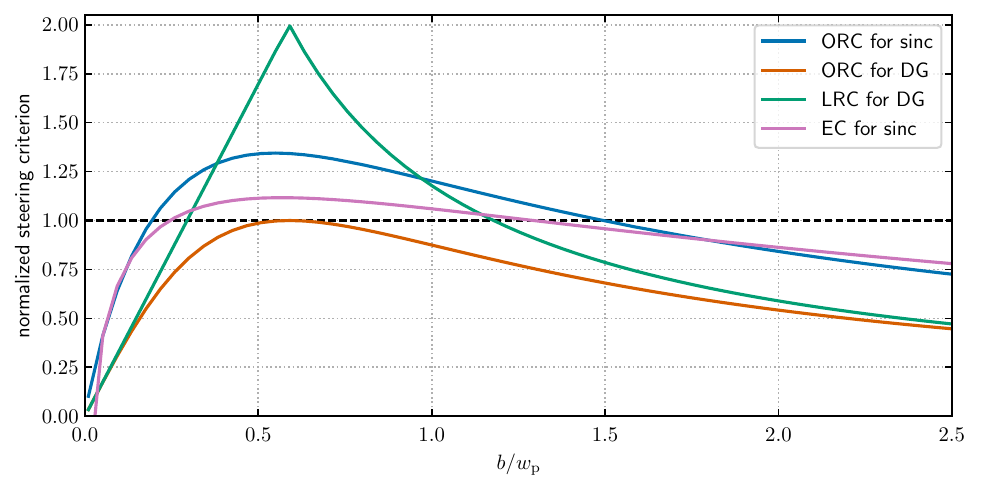}
        \caption{
            Variance-based and entropic steering criteria for both the $\sinc$-based wave function and the DG approximation as a function of the dimensionless ratio $b/w_\rmp$, which controls the entanglement within the respective models.
            The criteria are normalized such that a value below one certifies steering.
            The LRC with fixed linear estimation coefficients and the minimized LRC for the $\sinc$-based wave function are not shown, as neither can certify steering for any finite, positive value of $b/w_\rmp$, as discussed in \cref{sec:methods-LRC}.
            The EC for the DG approximation is not shown, as it certifies steering over the same parameter range as the ORC.
            Likewise, the minimized LRC for the DG approximation is not shown, as it coincides with the ORC.
        }
        \label{fig:comparison-criteria}
    \end{figure*}

    We compare the different criteria introduced in \cref{sec:fundamentals} for both the full wave function and the DG approximation in \cref{fig:comparison-criteria}.
    First, the ORC for the DG approximation is always smaller than the LRC evaluated with $g=\pm1$ and $\tilde{g}=\mp1$ for the DG approximation.
    This confirms that the LRC is a weaker criterion than the ORC, as expected.
    Notably, there are parameter regimes where the LRC fails to certify steering for the DG approximation, namely $b/w_{\rmp} \in \left( (4\sqrt{\alpha})^{-1}, \sqrt{\alpha}^{-1} \right)$ or $b/w_{\rmp} \in (0.295, 1.179)$ for $\alpha=0.72$.
    Here, we choose $\alpha=0.72$ as an illustrative value, for which the $\sinc$ function and its Gaussian approximation coincide at $1/\rme^2$ of their peak amplitude \cite{gomezQuantifyingNonGaussianityState2012}.
    On the other hand, the ORC for the DG approximation fails to certify steering only for $b/w_\rmp=(2\sqrt{\alpha})^{-1}$ or $b/w_\rmp\approx0.589$ for $\alpha=0.72$, i.e., when $C_{\text{DG}}(\vec{r}_{\rms},\vec{r}_{\rmi})$ is separable.

    Second, the ORC for the full $\sinc$-based biphoton wave function is larger than the ORC for the DG approximation throughout the plotted parameter range.
    Most importantly, in the regime $b/w_{\rmp} \in (0.192, 1.495)$, the ORC fails to certify steering.
    A qualitatively similar failure of the variance-based Reid criterion to certify steering was observed experimentally in Ref.\ \cite{walbornRevealingHiddenEinsteinPodolskyRosen2011}.
    The authors considered a non-Gaussian SPDC state generated using a Hermite-Gaussian pump, for which the characteristic spatial widths associated with the sum and difference coordinates were of the same order of magnitude.
    This is qualitatively reminiscent of the regime $b/w_{\rmp}\sim 1$ in our model, although the two configurations are not quantitatively equivalent.
    In that experiment, Gaussian spatial filtering was used to suppress the oscillatory tails of the $\sinc$ phase-matching function.
    Our analysis provides a precise characterization of the parameter regime in which this failure occurs for the full, unfiltered $\sinc$-based biphoton state considered here.
    As in Ref.~\cite{walbornRevealingHiddenEinsteinPodolskyRosen2011}, we find that the EC certifies EPR steering for a larger parameter range.
    However, even this criterion fails to certify steering for $b/w_{\rmp} \in [0.245, 1.294]$.
    By contrast, for the Hermite-Gaussian state considered in Ref.~\cite{walbornRevealingHiddenEinsteinPodolskyRosen2011}, the EC certifies steering for all width ratios in the theoretical model.
    This difference may be related to the tail behavior, since spatial filtering and the Hermite-Gaussian pump only introduce a polynomial prefactor to the DG model, such that the resulting distributions retain Gaussian rather than algebraic tails.
    Our results instead demonstrate the influence of the algebraic tails of the sinc-based state on the steering criteria.

    Neither the LRC evaluated with the fixed coefficients $g = \pm 1$ and $\tilde{g} = \mp 1$ nor the minimized LRC for the $\sinc$-based wave function is shown in \cref{fig:comparison-criteria}.
    The former diverges for all parameter values, whereas the latter equals $2$, as derived analytically in \cref{sec:methods-LRC}.
    Thus, neither can certify steering within the considered model.
    As mentioned in \cref{sec:fundamentals}, the minimized LRC for the DG approximation is the same as the ORC for the DG approximation \cite{reidColloquiumEinsteinPodolskyRosenParadox2009}.

    \begin{table*}[t]
        \caption{Summary of the parameter ranges where the different criteria can detect entanglement for both the full $\sinc$-based wave function and the DG approximation.
            The numerical boundaries are approximate.
            The DG ranges are given for general $\alpha$.
            Common choices in the literature include $\alpha=0.304$ , $0.72$, and $1$, as outlined in more detail in \cref{sec:results-alpha}.
        }
        \label{tab:summary}
        \begin{tabular}{c  c  c}\toprule
            & \multicolumn{2}{l}{parameter range $b/w_\rmp$ where entanglement is detected}
            \\
            \cmidrule(rl){2-3}
            criterion & $\sinc$-based wave function & DG approximation
            \\
            \midrule
            ORC & $[0, 0.192] \cup [1.495, \infty)$ & $[0,\infty) \setminus \{(2\sqrt{\alpha})^{-1}\}$
            \\
            minimized LRC & $\emptyset$ & same as ORC
            \\
            LRC & $\emptyset$ & $[0, (4\sqrt{\alpha})^{-1} ] \cup [(\sqrt{\alpha})^{-1}, \infty)$
            \\
            EC & $[0, 0.245] \cup [1.294, \infty)$ & same as ORC
            \\
            \bottomrule
        \end{tabular}
    \end{table*}

    The findings are summarized in \cref{tab:summary} and can be used as a reference to assess the suitability of the different criteria depending on the parameters of the system.

    For an illustrative set of realistic physical parameters, we use \cref{eq:relation-to-phys-params} and consider $\lambda \approx \SI{800}{\nano\meter}$ and $n_s\approx1.66$, as for ordinary-polarized photons in a BBO crystal.
    For crystal lengths of $L=\SI{2}{\milli\meter}$ to $L=\SI{10}{\milli\meter}$, the ORC ceases to certify steering when the pump waist is reduced below approximately $w_\rmp\approx\SI{23}{\micro\meter}$ and $w_\rmp\approx\SI{51}{\micro\meter}$, respectively.
    Thus, for a broad range of experimentally relevant pump waists, exceeding a few tens of micrometers depending on the crystal length, both the ORC and EC certify steering.
    Reducing the pump waist can bring the system into a regime where both criteria fail.
    Interestingly, both criteria certify steering again for $b/w_\rmp>1.495$, corresponding to pump waists below approximately $\SI{2.9}{\micro\meter}$ to $\SI{6.5}{\micro\meter}$ for the parameters considered here.
    Furthermore, the dominant position and momentum correlations are reversed in this regime.
    The phase-matching function restricts the momentum difference more strongly than the pump envelope restricts the momentum sum, favoring correlated transverse momenta and anticorrelated transverse positions.
    For sufficiently tight focusing, however, the paraxial approximation underlying our model breaks down.
    Depending on the physical parameters, this may occur either before or after the onset of the reentrant steering regime.

    \subsection{Comparison to Schmidt number}
        \begin{figure}[t]
            \centering
            \includegraphics[width=\linewidth]{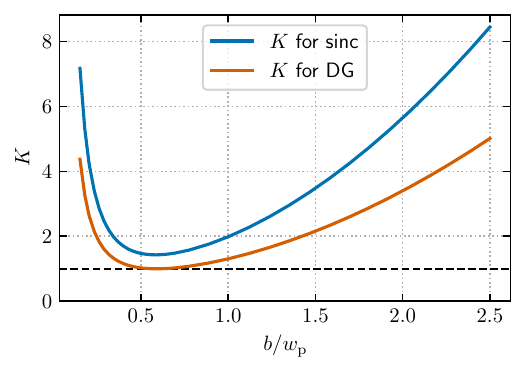}
            \caption{Schmidt number $K$ shown for the sinc-based wave function and the DG approximation with $\alpha=0.72$ as an illustrative choice.
                The horizontal line at $K=1$ indicates the separability limit.
            }
            \label{fig:Schmidt}
        \end{figure}
        It is interesting to compare the qualitative behavior of the steering criteria to that of the Schmidt number $K$, as introduced in \cref{sec:entanglementBiphoton}.
        In the DG approximation, the Schmidt number can be computed analytically \cite{lawAnalysisInterpretationHigh2004} and reads
        \begin{equation}
            K = \frac{1}{4} \left( 2 \sqrt{\alpha} \frac{b}{w_\rmp} + \frac{1}{2\sqrt{\alpha}} \frac{w_\rmp}{b} \right)^2 .
            \label{eq:DGSchmidtNumber}
        \end{equation}
        For the $\sinc$-based wave function, the Schmidt number is computed numerically.
        The details of our implementation are provided in \cref{app:Schmidt}.
        The Schmidt number for both states is shown in \cref{fig:Schmidt}.

        First, we note the similarity in the qualitative behavior of the Schmidt number $K$ and the various steering parameters in \cref{fig:comparison-criteria}.
While a smaller Schmidt number corresponds to less entanglement, smaller values of the steering parameters do not necessarily imply stronger entanglement, since these parameters are not, in general, entanglement monotones. Despite this distinction, the Schmidt number attains its minimum and the steering parameters attain their maxima in the vicinity of $b/w_\rmp \approx 0.5$ to $0.6$ for both models.
        For $b / w_\rmp \to 0$ we observe a sharp increase of $K$ and a sharp decrease of $\Delta$ and $\CH$, while for $ b / w_\rmp \gtrsim 1$ the increase of $K$ and decrease of $\Delta$ and $\CH$ is more gradual.
        For the DG approximation, this is clear by noting $\DGORC^2 = \frac{1}{K}$, as has been pointed out by Ref.\ \cite{gomezQuantifyingNonGaussianityState2012}.
        For the $\sinc$-based wave function that connection is not as direct but still present \cite{gomezQuantifyingNonGaussianityState2012}.
        Furthermore, Ref.\ \cite{schneelochQuantifyingHighdimensionalEntanglement2018} provided a connection between the EC and different entanglement measures.
        Our study is consistent with this connection, although it also highlights an interesting difference.
        The Schmidt number attains its minimum at $b / w_\rmp \approx 0.59$, while the ORC and EC attain their maxima at $b / w_\rmp \approx 0.55$ for the $\sinc$-based model.

        Furthermore, we highlight the difference between the $\sinc$-based wave function and the DG approximation.
        Considering only the violation of the steering criteria, one might be tempted to conclude that the biphoton wave function in the DG approximation is more entangled than the $\sinc$-based state.
        However, even though the DG approximation exhibits stronger violations of the steering criteria, this does not necessarily imply stronger entanglement.
        In fact, the Schmidt number reveals that the opposite is true: the $\sinc$-based state is generally more entangled for $\alpha=0.72$.
        Fine-tuning $\alpha$ can, on the other hand, alter this behavior for either small or large $b / w_\rmp$.
        This highlights the strong dependence of the entanglement of the DG state on the tuning parameter $\alpha$.
        We explore this dependence further in the following section.

    \subsection{Arbitrariness in the choice of $\alpha$}\label{sec:results-alpha}

\begin{figure}[t]
            \centering
            \includegraphics[width=\linewidth]{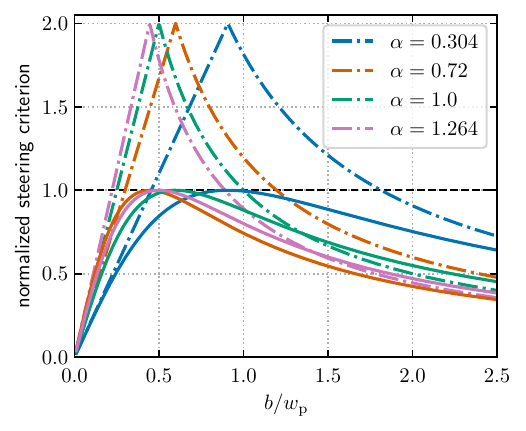}
            \caption{The LRC evaluated with fixed linear estimation coefficients $g=\pm1$ and $\tilde{g}=\mp1$ (dash-dotted lines) and the
                ORC (solid lines) for  the DG approximation as a function of $b/w_\rmp$ for different choices of $\alpha$.
                These choices are motivated in the main text.
            }
            \label{fig:DG-different-alpha}
        \end{figure}

        In the DG approximation in \cref{eq:DG-approx-mom,eq:DG-approx-pos}, we introduced the parameter $\alpha$ to tune the approximation.
        This is a standard practice when using the DG approximation, also in the context of EPR correlation studies \cite{gomezQuantifyingNonGaussianityState2012}.
        However, this parameter strongly influences the steering criteria predicted by the approximated state, as well as the amount of entanglement quantified by the Schmidt number.
        We demonstrate this influence on the steering criteria in \cref{fig:DG-different-alpha}.

        We have chosen four different values for $\alpha$.
        The first choice, $\alpha\approx0.304$, matches the $1/\rme$ widths of the $\sinc^2$ phase-matching distribution and its Gaussian approximation in momentum space, such as done in Ref.\ \cite{joobeurCoherencePropertiesEntangled1996}.\footnote{Note that Ref.\ \cite{joobeurCoherencePropertiesEntangled1996} uses different conventions for the wave functions, which produce a numerically different $\alpha$.}
        The second choice, $\alpha\approx 1.264$, matches the $1/\rme$ widths of the $\sineInt^2$ phase-matching distribution and its Gaussian approximation in position space.
        The third choice, $\alpha\approx0.72$, maximizes the fidelity between the $\sinc$-based wave function and the DG approximation \cite{baghdasaryanMaximizingValidityGaussian2022}.
        The fourth choice, $\alpha=1$, corresponds to the approximation without an additional adjustment factor and is used, e.g., in Ref.~\cite{lawAnalysisInterpretationHigh2004} for studying the Schmidt number.

        We find that the parameter regimes where steering can be certified depend strongly on the choice of $\alpha$.
        Experimentally, the LRC is often estimated by fitting Gaussian profiles to the measured JPD along the $r_{\pm}$ and $p_{\mp}$ axes \cite{edgarImagingHighDimensionalSpatial2012}.
        However, the fitted widths do not necessarily correspond to the actual standard deviations of non-Gaussian distributions.
        In fact, matching the widths in momentum and position space separately yields the largest difference in $\alpha$ among the four cases considered.
        Comparing the resulting Gaussian estimates to the ORC and EC of the full wave function in \cref{fig:comparison-criteria}, we conclude that they do not generally reproduce the steering behavior of the full $\sinc$-based state.

    \subsection{Experimental estimates of correlation widths}\label{sec:experimental-widths}
        The dependence on $\alpha$ also raises the question of how Gaussian estimates obtained from experimental correlation measurements relate to the steering criteria considered here.
        Camera-based measurements have enabled the characterization and certification of high-dimensional spatial entanglement under increasingly demanding experimental conditions.
        In particular, Ref.~\cite{courmeManipulationCertification2023} demonstrated the transmission and certification of high-dimensional entanglement through a scattering medium using wavefront shaping and camera-based correlation measurements.
        Reference~\cite{guitterAccidentalCoincidencesCamera2025} systematically investigated how camera characteristics, accidental coincidences, and Gaussian approximations affect entanglement certification, clarifying the role of these effects in the interpretation of experimental data.

        Our work complements these experimental studies by isolating the influence of the intrinsic non-Gaussian phase-matching function within an idealized source model, without accidental coincidences or detector imperfections.
        For Gaussian distributions, the standard-deviation parameters extracted from ideal Gaussian fits coincide with the actual standard deviations.
        For the $\sinc$-based state, however, the central-peak widths and the second moments characterize different properties of the distributions even before experimental imperfections are included.
        We therefore distinguish direct evaluation of the variances from estimates based on $1/\rme$ widths or Gaussian fits.

        For a Gaussian probability density, the $1/\rme$ half-width $W$ is related to the variance by ${\Delta^2=W^2/2}$.
        Applying this conversion to a non-Gaussian distribution defines a Gaussian-equivalent width.
        Matching this width fixes an effective value of $\alpha$ for the selected profile.
        However, as discussed in \cref{sec:results-alpha}, matching the position- and momentum-space profiles generally yields different values of $\alpha$.
        The independently matched widths therefore need not correspond to a single DG state.
        Moreover, the matching must be performed for the distribution actually measured, since a Cartesian marginal and a section through the full distribution need not have the same width.

        The $1/\rme$ widths can also be related directly to the entanglement of the $\sinc$-based state.
        For example, the ratio of the $1/\rme$ half-widths of the radial momentum-space sum- and difference-coordinate profiles satisfies $W_{p_+}/W_{p_-}\approx1.103\,b/w_\rmp$.
        Thus, measuring this ratio determines $b/w_\rmp$ and, through the numerically calculated Schmidt number of the full $\sinc$-based state, provides an estimate of its entanglement without invoking the DG approximation.
        Since the Schmidt number exceeds one for every finite, positive $b/w_\rmp$, the inferred value indicates entanglement within the assumed pure-state model.
        However, the same widths could also arise from separable states outside this model, i.e., the inferred Schmidt number provides a model-dependent characterization of entanglement, but does not constitute an independent entanglement witness.

        Alternatively, Gaussian-equivalent widths can be obtained by fitting Gaussian profiles to the measured distributions.
        Such estimates depend on the fitting range, weighting, and the treatment of background contributions.
        For example, an unweighted least-squares fit of $A\exp(-2\alpha b^2p_-^2)$ to the ideal two-dimensional $\sinc^2(b^2p_-^2)$ distribution, with free amplitude $A$ and integration over the full transverse plane, yields $\alpha\approx0.401$, compared with $\alpha\approx0.304$ obtained by matching the $1/\rme$ widths.
        The corresponding Gaussian variance is finite, $\Delta^2 p_{-,x}=1/(4\alpha b^2)$, whereas the variance of the $\sinc$-based distribution diverges.
        
A similar discrepancy between Gaussian estimates and directly evaluated variances was observed experimentally in Ref.~\cite{guitterAccidentalCoincidencesCamera2025}, where a violation of the linear Reid inequality was obtained using Gaussian width estimates but not when the variances were evaluated directly from the measured distributions.
While the authors relate this discrepancy to the influence of residual accidental coincidences, our results identify a complementary physical mechanism that may contribute to this observation. Specifically, the intrinsic algebraic tails of the spatial correlation distributions can prevent steering certification even in the absence of accidental coincidences.
Disentangling these two contributions under realistic detection conditions would be an interesting subject for future experimental investigations.

        More generally, replacing the standard deviations in the Reid expression by Gaussian-equivalent width estimates defines a model-dependent proxy.
        Values below the Reid threshold do not, by themselves, certify steering of the non-Gaussian state.
        The distinction between fitted correlation widths and actual variances is therefore essential when relating the predictions of the DG approximation to experimental steering measurements.

\section{Parity-assisted steering certification}\label{sec:parity-steering}
    The preceding results identify an intermediate parameter regime in which neither the ORC nor the EC certifies steering, although the pure $\sinc$-based biphoton state remains entangled. 
Since every pure entangled bipartite state is steerable \cite{cavalcantiExperimentalCriteriaSteering2009}, the question is thus how steering in this regime can be certified using experimentally accessible local measurements.
    To address this question, we consider a parity-assisted criterion that combines spatial-parity measurements with sign-binned position or momentum measurements.
    The additional parity observable probes spatial coherence that is not directly accessed by the position- and momentum-space probability distributions considered above.

    \subsection{A parity-assisted steering inequality}
        Steering criteria based on correlations of bounded observables provide an alternative to the variance- or entropy-based criteria considered above \cite{kogiasHierarchySteeringCriteria2015,cavalcantiAnalogClauserHorne2015,uolaQuantumSteering2020}.
        For the signal as well as the idler photon, we introduce the spatial-parity operator $\hat\Pi_j$ ($j=\rms,\rmi$), which reflects the $x$-coordinate while leaving the orthogonal coordinate unchanged,
        \begin{align}
            \hat\Pi_j|x,y\rangle_j = |-x,y\rangle_j.
            \label{eq:parity-operator}
        \end{align}
        The reflection is taken about the pump center in the reference plane specified in \cref{sec:fundamentals}.
        We also introduce the sign observables
        \begin{align}
            \hat S_{r,j} = \operatorname{sgn}(\hat r_{j,x}),\qquad
            \hat S_{p,j} = \operatorname{sgn}(\hat p_{j,x}).
            \label{eq:sign-observables}
        \end{align}
        The sign measurements distinguish positive and negative position or momentum outcomes, whereas the parity measurement distinguishes even and odd spatial components.
        These observables have outcomes $\pm1$ and satisfy $\hat\Pi_j^2=\hat S_{r,j}^2=\hat S_{p,j}^2=\id$.
        Furthermore, spatial parity anticommutes with both sign observables,
        \begin{align}
            \{\hat\Pi_j,\hat S_{r,j}\}=0,\qquad
            \{\hat\Pi_j,\hat S_{p,j}\}=0.
            \label{eq:parity-anticommutation}
        \end{align}
        Thus, any local quantum state of the idler photon obeys
        \begin{align}
            \langle\hat\Pi_\rmi\rangle^2 + \langle\hat S_{\xi,\rmi}\rangle^2 \leq 1,\qquad \xi=r,p.
            \label{eq:parity-local-bound}
        \end{align}

        We define the parity and sign correlations by
        \begin{align}
            E_\Pi = \langle\hat\Pi_\rms\hat\Pi_\rmi\rangle,\quad
            E_r = \langle\hat S_{r,\rms}\hat S_{r,\rmi}\rangle,\quad
            E_p = \langle\hat S_{p,\rms}\hat S_{p,\rmi}\rangle.
            \label{eq:parity-sign-correlations}
        \end{align}
        To test steering from signal to idler, we identify the signal photon with Alice's subsystem and the idler photon with Bob's.
        In an LHS model, the correlations are averages over Bob's local quantum states, weighted by Alice's response averages $a_\Pi(\lambda)$ and $a_\xi(\lambda)$, whose absolute values cannot exceed one.
        Convexity and \cref{eq:parity-local-bound} then imply
        \begin{align}
            E_\Pi^2+E_\xi^2 &\leq
            \int\dd{\lambda}\,\mu(\lambda) \bigl[a_\Pi(\lambda)^2\langle\hat\Pi_\rmi\rangle_\lambda^2
                +a_\xi(\lambda)^2\langle\hat S_{\xi,\rmi}\rangle_\lambda^2\bigr] \notag
            \\
            & \leq1,
            \label{eq:parity-LHS-bound}
        \end{align}
        for $\xi=r,p$, where $\mu(\lambda)$ is the normalized distribution of hidden variables and the subscript $\lambda$ denotes expectation values in Bob's corresponding local state.
        This leads to the parity-assisted steering criterion
        \begin{align}
            \mathcal{S}\equiv E_\Pi^2+\max(E_r^2,E_p^2)>1.
            \label{eq:parity-steering-criterion}
        \end{align}
        The maximum selects the stronger of the two inequalities in \cref{eq:parity-LHS-bound}.
        Thus, parity measurements combined with either position-sign or momentum-sign measurements can suffice to certify steering.
        All observables are bounded, so their correlations remain finite even when the position and momentum variances diverge.

        The CHSH-type inequality in \cref{eq:parity-LHS-bound} is identical to the general CHSH inequality for steering derived in Ref.\ \cite{cavalcantiAnalogClauserHorne2015} for our measurement scenario of $\hat \Pi_j$ and $\hat{S}_{\xi, j}$.
        This can directly be seen by noting that the cross-terms vanish $\langle \hat{\Pi}_\rms \hat{S}_{\xi,\rmi} \rangle = 0 = \langle \hat{\Pi}_\rmi \hat{S}_{\xi,\rms} \rangle$.

    \subsection{Application to the biphoton state}
        The momentum-space biphoton amplitude in \cref{eq:JPA-full-wf-mom} is invariant under simultaneous reflection of the signal and idler $x$-components, since this leaves $p_+^2$ and $p_-^2$ unchanged.
        Fourier transformation preserves this symmetry, such that the position-space amplitude in \cref{eq:JPA-full-wf-pos} is likewise invariant under simultaneous reflection of the signal and idler $x$-coordinates.
        Hence, the state is an eigenstate of the product of the two parity operators,
        \begin{align}
            \hat\Pi_\rms\hat\Pi_\rmi|\psi\rangle=|\psi\rangle,
            \qquad E_\Pi=1.
            \label{eq:biphoton-parity}
        \end{align}
        For the ideal state, \cref{eq:parity-steering-criterion} therefore certifies steering whenever at least one of the sign correlations is nonzero.
        The position-sign correlation can be obtained directly from the Cartesian marginal distribution,
        \begin{align}
            E_r = \int\dd{r_{\rms,x}}\dd{r_{\rmi,x}}\,
            \CP(r_{\rms,x},r_{\rmi,x})
            \operatorname{sgn}(r_{\rms,x}) \operatorname{sgn}(r_{\rmi,x}),
            \label{eq:position-sign-integral}
        \end{align}
        and similarly for $E_p$.
        As in \cref{sec:methods}, the orthogonal transverse components are integrated out rather than fixed, retaining the full two-dimensional structure of the state.

        The evaluation simplifies because the sum and difference coordinates are statistically independent.
        Moreover, $4r_{\rms,x}r_{\rmi,x}=r_{+,x}^2-r_{-,x}^2$, and analogously in momentum space.
        The sign correlations therefore distinguish whether the absolute sum coordinate exceeds the absolute difference coordinate.
        Performing the integrals over the Gaussian sum-coordinate distributions and expressing the remaining marginals through the functions $F$ and $\tilde F$ introduced in \cref{eq:EC-F-Pos,eq:EC-F-Mom} for the EC, we obtain
        \begin{align}
            E_r &= \frac{8}{\pi^{3/2}}\int_0^\infty\dd{u}\, F(u^2)\operatorname{erfc}\!\left(2\sqrt{2}\frac{b}{w_\rmp}u\right)-1,
            \label{eq:parity-Cr}
            \\
            E_p &=\frac{4}{\pi^{3/2}}\int_0^\infty\dd{u}\, \tilde{F}(u^2)\operatorname{erfc}\!\left(\frac{w_\rmp}{2b}u\right)-1,
            \label{eq:parity-Cp}
        \end{align}
        where $\operatorname{erfc}$ denotes the complementary error function.
        These expressions can be evaluated using the representations of $F$ and $\tilde F$ discussed in \cref{app:constantsEC}.

\begin{figure}[t]
            \centering
            \includegraphics[width=\linewidthhalf]{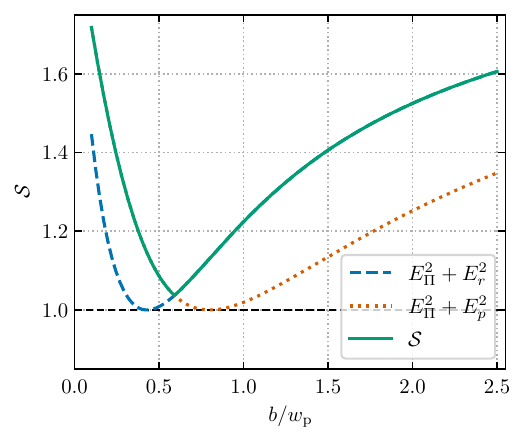}
            \caption{
                Parity-assisted steering criterion as a function of $b/w_\rmp$ for the $\sinc$-based biphoton wave function.
                We show $E_\Pi^2 + E_r^2$ (blue dashed), $E_\Pi^2 + E_p^2$ (orange dotted), and our proposed steering criterion $\mathcal{S}$ (green solid), defined as the maximum of the former two.
                The horizontal line denotes the steering bound $\mathcal{S}=1$, above which steering is certified.
            }
            \label{fig:parity}
        \end{figure}

        Since $F$ and $\tilde{F}$ are proportional to nonnegative marginal densities and $\operatorname{erfc}$ is a strictly decreasing function, \cref{eq:parity-Cr,eq:parity-Cp} show that $E_r$ is strictly decreasing and $E_p$ strictly increasing with $b/w_\rmp$.
        The correlations approach $(E_r,E_p)=(1,-1)$ as $b/w_\rmp\to0$ and $(-1,1)$ as $b/w_\rmp\to\infty$.
        Each correlation therefore has a single zero.
        Numerically, these occur at
        \begin{align}
            \begin{aligned}
                E_r=0&\quad\text{for}\quad b/w_\rmp\approx0.429,
            \\
                E_p=0&\quad\text{for}\quad b/w_\rmp\approx0.800.
            \end{aligned}
            \label{eq:parity-sign-zeros}
        \end{align}
        The two correlations thus never vanish simultaneously.
        Therefore, the parity-assisted criterion certifies steering for every finite, positive $b/w_\rmp$ within the considered model, including the intermediate regime where both the ORC and EC fail.
        This is illustrated in \cref{fig:parity}.

        Having established that the parity-assisted criterion certifies steering throughout the considered parameter range, we now quantify its minimum violation.
        Between the two zeros, both sign correlations are negative, and the minimum of $\mathcal{S}$ occurs where $E_r = E_p$.
        Numerically, this occurs at $b/w_\rmp \approx 0.591$, with
        \begin{align}
            \min_{b/w_\rmp>0}\mathcal{S} \approx 1.037 > 1.
        \end{align}
        Thus, the minimum lies approximately $3.7\%$ above the steering bound.
        In both limits $b/w_\rmp \to 0$ and $b/w_\rmp \to \infty$, we obtain $\mathcal{S} \to 2$.
        These limits refer to the idealized model and do not extend the validity of the paraxial approximation.

        For comparison, in the DG approximation the position and momentum sign correlations vanish simultaneously at $\sigma_+=\sigma_-$, corresponding to $b/w_\rmp=1/(2\sqrt{\alpha})$.
        At this separable point, the parity-assisted criterion is saturated, $\mathcal{S}=1$, and does not certify steering.

        The sign correlations $E_r$ and $E_p$ can be extracted directly from the measured position- and momentum-space JPDs by grouping each photon's outcomes according to the sign of its $x$-component.
        In fact, it is sufficient to distinguish whether each photon's measured position or momentum component is positive or negative.
        The corresponding sign correlation is obtained by subtracting the total probability of opposite signs from that of equal signs.
        The precise positions or momenta within each bin need not be resolved.

        The additional measurement required by this criterion is spatial parity.
        Interferometric analyzers that separate even and odd transverse spatial components have been implemented for SPDC photons \cite{yarnallExperimentalViolationSpatialParity2007,yarnallSynthesisSpatialParity2007}. 
The robustness of the criterion against imperfect parity measurements, finite detection ranges, and losses requires further investigation. 
Nevertheless, our results demonstrate that the detection gap for the ideal biphoton state can be closed by adding a coherence-sensitive measurement. Whether this gap can also be closed using only the position- and momentum-space probability distributions remains an open question.

\section{Conclusion} \label{sec:conclusions}

    We investigated how the double-Gaussian approximation affects the certification of EPR steering in the transverse spatial degrees of freedom of SPDC photon pairs.
    To this end, we compared the linear Reid criterion, the optimal Reid criterion, and an entropic criterion for the $\sinc$-based biphoton state and its Gaussian approximation.
    For the $\sinc$-based state, the fixed-coefficient LRC based on the variances of position and momentum sums and differences diverges because the algebraic tails produce divergent moments in the difference coordinates.
    Optimizing the linear estimation coefficients yields a finite criterion, but still does not certify steering for any finite, positive $b / w_\rmp$ within the considered paraxial model.
    The DG approximation removes these divergences by replacing the algebraic tail by a Gaussian one and predicts steering according to the LRC over parameter ranges that depend on the chosen coefficients.
    Thus, Gaussian estimates of distribution widths do not necessarily reproduce the steering predictions of the $\sinc$-based model.

    For the $\sinc$-based state, we derived efficiently computable expressions for the ORC and EC and numerically determined the parameter regions where they certify steering.
    The EC certifies steering over a broader range than the ORC, but both leave an intermediate regime in which steering is not certified.
    Within the DG approximation, the predicted steering regions also depend strongly on the Gaussian width parameter $\alpha$.
    Thus, the choice of $\alpha$ introduces an additional dependence into predictions based on this approximation.
    These results show that the DG approximation can change steering predictions qualitatively.
    Furthermore, comparison with the Schmidt number shows that stronger violations of the steering criteria do not generally imply stronger entanglement.
    While the ORC is directly related to the Schmidt number for the pure DG states through $\DGORC^2=1/K$, the steering criteria are not, in general, entanglement monotones.

    Since the pure $\sinc$-based state remains entangled and hence steerable throughout the considered parameter range \cite{lawAnalysisInterpretationHigh2004,quesadaGaussianFunctionsAre2018,wisemanSteeringEntanglementNonlocality2007}, the intermediate regime in which neither the ORC nor the EC certifies steering reflects a limitation of these criteria.
    To overcome this limitation, we proposed a new parity-assisted steering criterion, based on correlations of the parity and sign observables.
    We showed how to efficiently compute this criterion and demonstrated that it certifies steering for every finite, positive value of $b/w_\rmp$ within the considered model.
    The minimum value of $\mathcal{S}\approx1.037$ is attained close to the minimum of the Schmidt number, within the intermediate regime where both the ORC and EC fail.
    The experimental accessibility of both parity and sign observables opens up a promising route towards demonstrating EPR steering in regimes inaccessible to conventional variance-based and entropic criteria.

    Our results rely on the paraxial model with unbounded transverse momenta.
    Since the divergent moments depend on the distribution tails, an important next step is to assess their behavior beyond the paraxial approximation, as well as the influence of finite experimental detection ranges in position and momentum on the inferred variances.
    Finite detector resolution introduces a further coarse-graining effect.
    Existing treatments of finite measurement ranges and coarse-grained steering criteria and uncertainty relations \cite{rayMissingDataOutside2013,tascaReliableEntanglementDetection2013,schneelochDemonstratingContinuousVariable2015,toscanoUncertaintyRelationsCoarse2018} provide a starting point for extending our analysis to realistic detection conditions.

    For the parity-assisted criterion, an important next step is to assess its robustness against imperfect parity measurements, finite spatial collection ranges, and photon losses, particularly in the regime where the violation of the steering bound is smallest.
    Extending the analysis to other pump profiles and phase-matching functions would further clarify how the spatial structure of the state affects steering certification.
    In particular, it would be interesting to investigate to what extent the parity-assisted approach can exploit the spatial symmetries of more general biphoton states.

\section*{Data availability}

    The data that support the findings of this article and the underlying code base used to generate it are openly available \cite{emil_d_2026_25244563}.

    \begin{acknowledgments}
        We express our gratitude to J.\ Sperling and A.\ Seeliger for insightful discussions.
        We acknowledge funding by the Deutsche Forschungsgemeinschaft (DFG, German Research Foundation) -- Project-ID 398816777 -- SFB 1375 NOA (project A7).
    \end{acknowledgments}

\appendix
\crefalias{section}{appendix}

\section{Computation of constants for the EC}\label{app:constantsEC}
    We evaluate the dimensionless constants $\tilde{c}$ and $c$ introduced in the main text.
    The symbol $\sim$ denotes asymptotic equality, whereas the tilde, e.g., in $\tilde{c}$ and $\tilde{F}$, indicates momentum-space quantities and has no asymptotic meaning.

    \subsection{Momentum space}
        The integral defining $\tilde{F}$ can be evaluated in terms of the Fresnel integrals,
        \begin{align}\label{eq:app-F-mom}
            \tilde{F}(x^2) &= \frac{\sqrt{\pi}}{x^3}\left[(1+2x^2)C\!\left(\sqrt{\frac{2}{\pi}} x\right) \right.
            \notag \\
                &\quad \left. +(1-2x^2)S\!\left(\sqrt{\frac{2}{\pi}} x\right) \right]
            -\frac{2}{x^2}\sin\!\left(x^2+\frac{\pi}{4}\right),
        \end{align}
        where $C(z)=\int_0^z\dd{t}\cos(\pi t^2/2)$ and $S(z)=\int_0^z\dd{t}\sin(\pi t^2/2)$.
        The leading nonoscillatory tail associated with $C(z),S(z) \overset{z \to \infty}{\longrightarrow} 1/2$ is $\tilde{F}(x^2)\sim \sqrt{\pi}/x^3$, which we use beyond a numerical cutoff $X$:
        \begin{equation}
            2\int_X^\infty\dd{x}\,\tilde{F}(x^2)\ln\tilde{F}(x^2)
            \simeq \frac{\sqrt{\pi}}{X^2}
            \left[\ln\!\left(\frac{\sqrt{\pi}}{X^3}\right)-\frac{3}{2}\right].
        \end{equation}
        We integrate numerically up to $X$ and vary $X$ to test for convergence.
        Increasing $X$ from $60$ to $100$ changes $\tilde{c}$ by less than $2\times 10^{-8}$.
        For $X=80$, including the asymptotic tail contribution, we give 7 digits of precision $\tilde{c}\approx 0.5437761$.

    \subsection{Position space}
        For $y=x^2>0$, write $F(y)=f_1(y)-f_2(y)$, where $f_1$ and $f_2$ denote the first and second integrals in the definition of $F$.
        At $y=0$, we use ${F(0)=[2\pi-4\ln(1+\sqrt{2})]/\sqrt{2}}$.
        Rotating their contours into the positive imaginary axis, after shifting $t\mapsto t+2$ in the second integral, yields
        \begin{align}\label{eq:app-F-pos-rotated}
            f_1(y) &= \sqrt{y}\int_0^\infty\dd{u}\,
            \frac{\ln(1+u^4/y^2)}{u^2}\rme^{-u^2},
            \\
            f_2(y) &= \sqrt{y}\,\Re\left[\rme^{\rmi(3\pi/4+2y)}
            \int_0^\infty\dd{v}\,
                \frac{\ln(1+\rmi v/y)}{(2y+\rmi v)^{3/2}}\rme^{-v}\right].
        \end{align}
        Here we use the principal branches of the logarithm and fractional power.
        These integrals have exponentially decaying integration kernels and avoid the rapidly oscillating factors of the original integrals.

        We expand the rotated integration kernels and perform a term-wise integration of the coefficients, giving the following large-$y$ asymptotic series
        \begin{align}\label{eq:app-F-pos-asymptotic}
            f_1(y) &\sim \sum_{n\geq1}\frac{(-1)^{n+1}}{2n}
            \Gamma\!\left(2n-\frac{1}{2}\right)y^{-2n+1/2},
            \\
            f_2(y) &\sim \sum_{n\geq1} \frac{(-1)^n n!} {2\sqrt{2}} \left(\sum_{k=0}^{n-1} \frac{(3/2)_k}{2^k k!(n-k)}\right)
            \notag
            \\
            &\qquad\times \frac{\sin(2y+\pi/4+n\pi/2)}{y^{n+1}},
        \end{align}
        with the rising factorial $(a)_k=\Gamma(a+k)/\Gamma(a)$.
        Let $F_N$ denote the difference of these series truncated after $n=N$.
        We split $c=c_1+c_2+c_3$ at $Y_1$ and $Y_2$, and evaluate
        \begin{align}
            c_1 &= 2\int_0^{\sqrt{Y_1}}\dd{x}\,F(x^2)\ln F(x^2),
            \\
            c_2 &\simeq \int_{Y_1}^{Y_2}\frac{\dd{y}}{\sqrt{y}}\,F_N(y)\ln F_N(y),
            \\
            c_3 &\simeq \frac{\sqrt{\pi}}{8Y_2}
            \left[\ln\!\left( \frac{\pi}{16 Y_2^3} \right) - 3\right].
        \end{align}
        For $c_1$, we use the contour-rotated integrals; integrating over $x$ avoids the $y^{-1/2}$ Jacobian at the origin.
        We compute $c_2$ using standard numerical integration techniques.
        The tail estimate for $c_3$ follows by retaining only $F(y)\sim\sqrt{\pi}\,y^{-3/2}/4$.
        We inserted $Y_1=60$, $Y_{2}=2000$, and $N=4$. 
        To test for convergence, we increased $Y_1$ from $60$ to $80$, $Y_{2}$ from $2000$ to $2500$, and $N$ from $4$ to $6$ and observed a relative change in $c$ by less than $3\times 10^{-8}$ for all three cases.
        We give $7$ digits of precision $c\approx-0.1300749$.

\section{Schmidt number}\label{app:Schmidt}
    Following Refs.\ \cite{lawAnalysisInterpretationHigh2004,miattoSpatialSchmidtModes2012}, we separate the angular and radial variables of \cref{eq:JPA-full-wf-mom}.
    In polar coordinates $\vec{p}_{\rms/\rmi}=(p_{\rms/\rmi},\theta_{\rms/\rmi})$, the amplitude depends only on the angular difference, since $p_\pm^2=p_\rms^2+p_\rmi^2\pm2p_\rms p_\rmi\cos(\theta_\rms-\theta_\rmi)$.
    Hence,
    \begin{align}
        \tilde{C}(\vec{p}_\rms,\vec{p}_\rmi)
        &=\sum_{m\in\IZ}A_m(p_\rms,p_\rmi)
        \rme^{\rmi m(\theta_\rms-\theta_\rmi)},
        \\
        A_m(p,q)&=\frac{1}{\pi}\int_0^\pi\dd{\theta}\,
        \tilde{C}\bigl((p,\theta),(q,0)\bigr)\cos(m\theta).
    \end{align}
    The coefficients are real and satisfy $A_m(p,q)=A_m(q,p)=A_{-m}(p,q)$.
    To absorb the radial Jacobian into the kernel, we decompose $\sqrt{pq}\,A_m(p,q)$ with respect to the integration measure $\mathrm{d}p$.

    For quadrature nodes $p_i$ and weights $w_i$, the symmetrized Nyström discretization of the kernel yields the matrix
    \begin{equation}
        (B_m)_{ij} \equiv \sqrt{w_iw_jp_ip_j}\,A_m(p_i,p_j).
    \end{equation}
    The singular values of $2\pi B_m$ approximate $\sqrt{\lambda_{nm}}$, where $n$ labels radial modes.
    Since $B_m$ is real and symmetric, $B_m B_m^\tp=B_m^2$, even when its eigenvalues have either sign.
    Thus, no explicit mode decomposition is needed: we compute only
    \begin{align}
        K_{\rmN,m} & \equiv \operatorname{tr}(B_m^2)
        =\sum_{i,j}(B_m)_{ij}^2,
        \\
        K_{\rmD,m} &\equiv \operatorname{tr}(B_m^4)
        =\sum_{i,j}(B_m^2)_{ij}^2.
    \end{align}
    Including both signs of $m$ yields
    \begin{equation}\label{eq:app-Schmidt-traces}
        K=\frac{\left[K_{\rmN,0}+2\sum_{m>0}K_{\rmN,m}\right]^2}
        {K_{\rmD,0}+2\sum_{m>0}K_{\rmD,m}}.
    \end{equation}
    Common amplitude and angular normalization factors cancel in this ratio.

    We use composite Gauss--Kronrod quadrature with an embedded five-point Gauss rule and eleven-point Kronrod rule on radial panels.
    The shared nodes allow the Gauss and Kronrod matrices to be constructed from the same kernel evaluations.
    Panels are bisected according to the blockwise discrepancies between the Gauss and Kronrod estimates of $K_{\rmN,m}$; however, both $K_{\rmN,m}$ and $K_{\rmD,m}$ are checked for convergence.
    We then enlarge the radial domain and extend the sum over $m$, monitoring $K_{\rmN,m}$, $K_{\rmD,m}$, and $K$.
    The algebraic tails require care, since small successive changes alone do not bound the omitted contributions and can lead to underestimating $K$.
    We benchmarked our numerical implementation against the analytical results for the DG model.
    For 21 equally spaced values of $b/w_\rmp$ between $0.15$ and $2.5$, the maximum relative deviation of the numerical Schmidt number from its analytical value was approximately $1.4\times10^{-4}$.
    However, owing to the Gaussian decay of the corresponding distributions, this benchmark does not assess the numerical challenges associated with the algebraic tails of the $\sinc$-based model.

\bibliography{refs}

\end{document}